\documentclass[letterpaper,twocolumn,10pt]{article}
\usepackage{usenix2019_v3} 
\usepackage{comment}

\usepackage{tikz}
\usepackage{amsmath}
\usepackage{enumitem}
\usepackage{array}
\usepackage{caption}
\usepackage{booktabs,pifont}

\begin{document}

\date{}

\title{\Large \bf Idunn: Closing the Gap Between Resource Controllers\\ and the Real Systems They Control}

\author{
{\rm Qiushi Lin}\\
The University of Texas at Austin
\and
{\rm Venkat Arun}\\
The University of Texas at Austin
\and
{\rm Jovan Stojkovic}\\
The University of Texas at Austin
}

\maketitle

\begin{abstract}
Resource controllers decide how many resources each service receives,
with the goal of meeting latency service-level objectives (SLOs) at
minimal cost. They rely on a system model that predicts how latency
responds to resources.
Such a model omits many features of the real system. While most
omissions are harmless, some are critical.
For instance, if
the model omits the network, the controller attributes the latency of a
slow link to insufficient CPU, and keeps adding cores that do not help.
Unfortunately, which omissions matter cannot be known in advance. Hence,
we argue that the system model should not be fixed at design time, but
should grow at runtime as the real system reveals missing features.
Based on this idea, we present \emph{Idunn}, a framework that makes the
system model explicit, dynamically detects when the real system departs
from it, and uses an AI agent instead of human experts to find and add
each missing feature. The agent first protects the SLO online with targeted fixes, and
then extends the controller offline to reclaim efficiency. On widely used 
microservice applications, Idunn reduces SLO violations by
27--37$\times$ compared to two state-of-the-art controllers, while using
46\% fewer cores than the one with less SLO violations.
\end{abstract}

\section{Introduction}
\label{sec:introduction}

Resource controllers are central to the efficiency of cloud systems. They continuously decide how many resources, such as CPU
cores, each service receives. Their goal is to meet
a latency service-level objective (SLO) with as few resources as
possible. The problem is especially hard for microservice
applications, which consist of tens of interdependent services whose load frequently changes~\cite{deathstarbench,sinan}. Consequently,
many controllers have been proposed~\cite{k8s-hpa,autopilot,firm,sinan,autothrottle,erms,ursa,aware,cilantro}.

Every resource controller relies on a
\emph{system model}, which describes how the system responds to resource
allocations. For example, a controller may model each service as a queue
whose latency depends only on its request rate and CPU allocation. Given
a load forecast, the controller uses this model to predict the latency
of candidate allocations, and selects the smallest allocation that meets
the SLO. Rule-based controllers encode such a model in hand-written
formulas\cite{erms,ursa,derm}. In contrast, learned controllers learn it from
data~\cite{sinan,firm,aware}.

A system model is an abstraction of the real system. It is simple by
design, which keeps it fast to evaluate and easy to calibrate. However, every
model omits features that can affect latency, such as interference from
co-located jobs or the network bandwidth.
Most omissions are harmless, but some are critical. For instance, when a
network link slows down, a CPU-only model attributes
the rising latency to insufficient CPU, and the controller keeps adding
cores that do not help.

Our analysis shows that such omissions are a major source of
SLO violations. We run two state-of-the-art controllers,
Sinan~\cite{sinan} and Autothrottle~\cite{autothrottle}, with four
runtime conditions that can happen in
production but neither controller models: a shift in request
mix~\cite{alibaba-trace}, co-located
jobs~\cite{paragon,bubbleup,heracles,parties}, capped CPU
frequency~\cite{dynamo,thunderbolt}, and limited network
bandwidth~\cite{grayfailure,failslow}. On average, 9.1\% and 12.8\% of their
requests, respectively, violate the SLO. In addition, a learned controller can drive the system into states that its training
data does not cover, since its inputs depend on its own past
allocations.

One response is to model every feature and train on every
state in advance. However, this is impractical. Which
omissions matter is unknown beforehand, every added feature must be
observed and calibrated, and data for unseen conditions and
states cannot be collected~\cite{cilantro}. We argue that a
controller's system model should not be fixed at design time, but should
grow whenever the real system reveals a missing feature. This principle
echoes counterexample-guided abstraction refinement~\cite{cegar}.
However, a controller faces a fundamentally harder setting. It must refine its model
at runtime, and a refinement may require new signals, actions, and
equations.

Growing a system model automatically raises three challenges. First,
the controller's assumptions must produce predictions that can be
checked against measurements, instead of remaining hidden in heuristics or
neural network weights. Second, the
controller must detect when its model is wrong, without knowing which
feature is missing. Third, the missing feature must be identified and
added to the controller. Today, this open-ended task is performed by
human experts. However, recent large language model (LLM) agents, which can read and
modify code, query monitoring data, and run
experiments~\cite{alphaevolve,adrs}, make it possible to automate this
task.

We present \emph{Idunn}, a framework that
automatically evolves resource controllers. Idunn introduces three main
ideas. First, Idunn makes the system model explicit by structuring the
controller into a \emph{load predictor}, an \emph{action proposer}, and
a \emph{safety wrapper}.
The load predictor and action proposer are learned components, while the wrapper encodes the system model as a
queueing model. It bounds the tail latency of each proposed allocation under
the load forecast, and rejects it if the bound exceeds the
SLO. The learned components decide what to try, and the
explicit model decides what is allowed. Hence, a learned
component facing inputs outside its training data can propose an
unsafe allocation, but cannot apply it. Second, Idunn detects
\emph{model gaps} by monitoring the assumptions behind each bound. When
the measured latency exceeds the bound, or the load departs from the
forecast, the model no longer matches the real system.
Third, Idunn closes each gap in three steps. It first
falls back, for a few seconds, to a generous allocation.
Then, an LLM agent diagnoses the gap with the
explicit model, and applies a targeted fix, such as routing traffic
away from a slow link. Finally, the agent evolves the controller offline
with the smallest change that restores safety, such as a new input,
action, or model term. Once validated, the evolved controller reclaims
the extra resources.

We evaluate Idunn as a resource  controller 
for microservices. 
The system runs on a 10-node cluster, with 480 threads in total, under widely used
microservice applications from DeathStarBench~\cite{deathstarbench},
driven by public Azure traces~\cite{azure-trace}.
In each run, we introduce a runtime condition (a shift in the request
mix, co-location, a CPU frequency cap, or a slow link), which no
controller models or sees during training. Compared to Sinan
and Autothrottle, Idunn reduces SLO violations by 27$\times$ and
37$\times$ on average, respectively, while using 46\% fewer cores than
Sinan. Idunn's evolution also helps baselines, but Idunn still reduces SLO violations by
1.9$\times$ and 2.6$\times$ over the evolved baselines, respectively.
Finally, Idunn stays safe on clusters of 5 to
20 nodes, and under various versions of each condition.  
We also show that Idunn's insights apply to other classes of previously non-modeled runtime conditions,  
such as 
memory bandwidth contention, network packet losses, or hung service replicas due to software issues.

This paper makes the following contributions:
\begin{itemize}[leftmargin=*,topsep=2pt,itemsep=2pt,parsep=0pt,partopsep=0pt]
  \item A characterization of how gaps in the system model cause SLO
  violations in state-of-the-art controllers.
  \item The principle of growing a controller's system model on demand,
  and a controller design that makes it explicit.
  \item Idunn, the first framework that automatically evolves a
  controller's system model at runtime.
  \item Evaluation of Idunn, against SOTA resource
  controllers.
\end{itemize}

\section{System-Model Gaps in Resource Controllers}
\label{sec:motivation}

To understand how resource controllers behave when the real system
departs from their system model, we run two state-of-the-art
controllers on a 10-node cluster. The system model of Sinan~\cite{sinan}
is a neural network  
that is learned from data (the  controller combines CNN and XGBoost). It predicts, from the
recent load and resource usage, if a candidate allocation will
violate the SLO. Autothrottle~\cite{autothrottle} sets a CPU throttling
target for each service with a learned policy, and adjusts the CPU quota
of each service to meet its target. Its system model is contained in
this policy. We run three
microservice applications from DeathStarBench~\cite{deathstarbench}
(SocialNetwork, Hotel Reservation, and MediaMicroservices), driven by
five public Azure traces~\cite{azure-trace}. In each run, we introduce
one of four \emph{runtime conditions}, which are changes in the workload
or the infrastructure that neither controller models: a shift in the
request mix toward request types that need more CPU (W1), CPU-intensive
jobs co-located on one node (W2), a CPU frequency cap on one node (W3),
and a bandwidth limit on one network link (W4). The infrastructure is
described in Section~\ref{sec:evaluation}. Here, we present our main
observations.

\begin{figure}[t]
  \centering
  \includegraphics[width=\columnwidth]{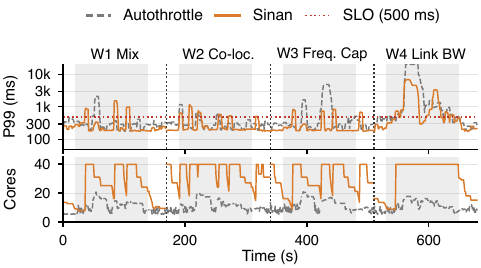}
  \caption{P99 latency (top) and allocated CPU cores (bottom) of Sinan
  and Autothrottle on SocialNetwork under four runtime conditions that the controllers do not model. 
  }
  \label{fig:motivation-strip}
  \vspace{-4mm}
\end{figure}

\vspace{2pt}
\noindent \textbf{Q1: Do state-of-the-art controllers meet the SLO when the
real system departs from their model?}
Figure~\ref{fig:motivation-strip} shows the P99 latency and the
allocated CPU cores of Sinan and Autothrottle on SocialNetwork under
each of the four conditions. Before a condition starts, both controllers
meet the SLO of 500\,ms. However, 1--17\,s after the condition starts,
both controllers violate the SLO, and they repeatedly violate it for as long
as the condition lasts. Across the three applications and four
conditions, 9.1\% and 12.8\% of the requests violate the SLO under Sinan
and Autothrottle, respectively.

Violations occur as each condition breaks an assumption of the
controllers' system model. Table~\ref{tab:conditions} lists the
assumption that each condition breaks. For example, both controllers
assume that the latency of a service depends only on its load and CPU
allocation. However, under W4, the responses of one replica are delayed
by its slow link. The controllers attribute the rising latency to
insufficient CPU and allocate more cores, which do not help.  
Thus, the violations are  
caused by \emph{missing features}, which are properties of the real system
that affect latency but that the model leaves out. We call such a
mismatch between the system model and the real system a \emph{model
gap}.

\begin{table}[h]
\vspace{0mm}
\centering
\footnotesize
\setlength{\tabcolsep}{4pt}
\renewcommand{\arraystretch}{1.1}
\caption{Runtime conditions, the model assumption that each breaks,
and the extension that a controller needs to handle it.}
\vspace{-2mm}
\label{tab:conditions}
\begin{tabular}{@{}>{\raggedright\arraybackslash}p{0.17\columnwidth}
                >{\raggedright\arraybackslash}p{0.31\columnwidth}
                >{\raggedright\arraybackslash}p{0.44\columnwidth}@{}}
\toprule
\textbf{Condition} & \textbf{Broken assumption} & \textbf{Required extension} \\
\midrule
\textbf{W1}\newline Request mix & All requests cost the same CPU &
Per-type load forecast and latency model \\
\midrule
\textbf{W2}\newline Co-location & Each core has a fixed capacity &
Observe other jobs' CPU use, and model the interference \\
\midrule
\textbf{W3}\newline Freq. cap & The CPU speed is fixed at its maximum &
Observe node frequency, model its effect, and route away \\
\midrule
\textbf{W4}\newline Slow link & The network is never a bottleneck &
Estimate replica bandwidth, model link delay, and route away \\
\bottomrule
\end{tabular}
\vspace{0mm}
\end{table}

Each of these conditions can happen in production. The request mix
shifts as users change their behavior~\cite{alibaba-trace}. Operators
co-locate batch jobs with latency-critical services to raise
utilization~\cite{paragon,bubbleup,heracles,parties}. Power and thermal limits cap the
CPU frequency~\cite{dynamo,thunderbolt}. Failing hardware and congestion
slow down individual links~\cite{grayfailure,failslow}. The controllers
leave these conditions out because modeling each one requires new
observations, new training data, and new code, and their designers
cannot anticipate every condition. Moreover, these four conditions are
only examples. Others, such as memory bandwidth contention\cite{caladan,parties}, slow disks\cite{failslow},
or a new software version\cite{fbdetect}, break other assumptions in the same way.

\vspace{2pt}
\noindent \textbf{Q2: Can we add every feature that might matter in advance?} 
A natural response is to extend the model with every feature that might
matter. However, every added feature must be observed, and its effect on
latency must be calibrated with data. The data must cover every strength
of each condition (e.g., how far the frequency is capped), every node or
link where the condition may occur, and every load level. In our
cluster, collecting the data for one combination of strength, location,
and load takes 0.27 cluster-hours. Hence, covering all the conditions
takes more than 500 cluster-hours, and covering their pairwise
combinations takes more than 8,000.

\begin{figure}[h]
  \vspace{0mm}
  \centering
  \includegraphics[width=0.9\columnwidth]{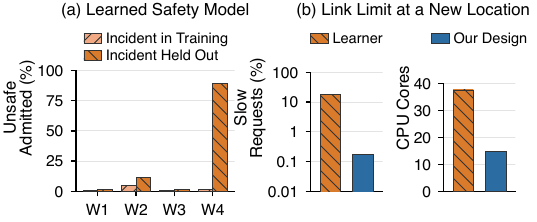}
  \vspace{-2mm}
  \caption{Safety model trained on all monitored metrics: (a)
  share of unsafe allocations that it admits when a condition is in or out of its training data, and (b) SLO violations and CPU cores
  when the bandwidth limit appears at a new location.}
  \label{fig:learning}
  \vspace{-1mm}
\end{figure}

Moreover, a learned model fails on conditions that its training data
does not cover, even when it observes every metric\cite{cardinality,ml-unsure}. We train a
learned safety model that decides if an allocation is safe, using
all of the $\sim$2,000 metrics that our cluster monitors, such as the
CPU and memory usage of each container, the CPU frequency of each node,
and the traffic on each network link.
Figure~\ref{fig:learning}a shows the share of unsafe allocations that
the model admits, when each condition is in its training data and when
it is held out. When a condition is in the training data, the model
admits at most 4.6\% of unsafe allocations. However, when W4 is held
out, it admits 89\%.

Adding a condition to the training data is not enough either, as the
condition must also be covered at every location. To show this, we
train the model with examples of the bandwidth limit on some of the
replicas' links, and then apply the limit to a replica whose link was
never limited in the training data. Figure~\ref{fig:learning}b shows that a controller that uses this
model then violates the SLO for 17\% of the requests. 

Therefore, a controller cannot model every feature in advance. Instead,
its system model must grow at runtime, whenever the real system reveals
a missing feature. This requires the controller to first notice that its
model is wrong.

\vspace{2pt}
\noindent \textbf{Q3: Can controllers tell when their model is wrong?}
A controller notices that its system model is wrong when the model's
predictions disagree with measurements. This signal is only useful if
the model predicts well when no feature is missing. Otherwise, the
controller cannot tell a missing feature apart from the model's usual
errors. We find two obstacles in today's controllers. First, they couple
load prediction with the allocation decision, so their predictions are
unreliable even when no feature is missing. Second, their system model is \emph{implicit}: it exists only in the
weights of a neural network or a learned policy, not as an
explicit relation between load, resources, and latency. Hence, its
errors remain hidden.

\begin{figure}[h]
\vspace{0mm}
  \centering
  \includegraphics[width=0.9\columnwidth]{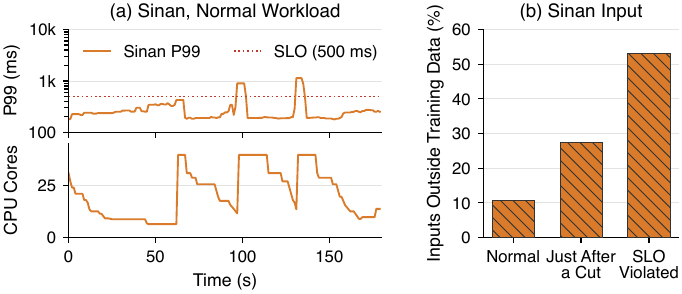}
  \vspace{-1mm}
  \caption{Sinan on SocialNetwork under a normal workload: (a) P99
  latency and allocated CPU cores over time, and (b) share of its inputs
  outside its training data in normal operation, right after it reduces
  its allocation, and during SLO violations.}
  \label{fig:sinan-feedback}
  \vspace{-5mm}
\end{figure}

We first look at the effect of coupling. Figure~\ref{fig:sinan-feedback}a
shows Sinan on SocialNetwork under a normal workload, with none of the
four conditions (W1--W4). We can see that Sinan repeatedly reduces its
allocation, and soon after violates the SLO. Sinan picks the smallest
allocation that its neural network predicts to be safe. Each reduction
changes the resource usage that Sinan feeds back into its neural
network. After a few
reductions, the usage reaches values that are rare in Sinan's training
data, where the neural network wrongly predicts that even less CPU is
safe.
Figure~\ref{fig:sinan-feedback}b confirms this. It shows the share of
Sinan's inputs that lie outside its training data. This share is 11\%
in normal operation, but rises to 27\% right after Sinan reduces its
allocation, and to 53\% while the SLO is violated. Hence, Sinan
violates the SLO in states where its predictions are unreliable.
Moreover, these violations look the same as those caused by a missing
feature, so Sinan cannot tell whether its system model has a gap.

We observe that the root cause is the coupling of load prediction with
the allocation decision. Sinan's neural network takes the recent load, the resource usage, and a
candidate allocation as inputs, and predicts
whether the allocation will violate the SLO. Since the resource usage
depends on Sinan's own past allocations, each decision changes the
inputs of the next one. As a result, Sinan can steer itself into states
that its training data does not cover. To isolate this effect, we
compare two versions of a neural network like Sinan's, trained on the
same data. In the coupled version, the network's inputs include the
controller's past allocations, as in Sinan. In the decoupled version, a
separate predictor forecasts the load, and the network sees only this forecast and the candidate allocation. We measure the share of the network's inputs that lie outside its training
data
during normal operation. With coupling, 21.7\% of the inputs lie outside
the training data. Without coupling, only 0.3\% do. Hence, separating
the load forecast from the allocation decision keeps a learned network within the data it was trained on.

We look at the second obstacle: the implicit system model. As
the model cannot be inspected directly, we test it through the
controller's decisions. To expose its errors, we check if each controller's decisions satisfy a basic
property of queueing systems, namely monotonicity. Suppose that a
controller rejects an allocation as unsafe for a given load. Then giving
a service even less CPU, or serving an even higher load with the same
allocation, makes requests wait longer, so the controller should reject
this case too. We encode each controller's decision with the Z3
solver~\cite{z3}, and search for pairs of inputs where the controller
rejects the first case but admits the second\cite{canopy}. For Sinan, halving the CPU
of every service turns 3.9\% of the rejected allocations into admitted
ones. Reducing the CPU of a single service by 20\% does so for 0.4\%,
and raising the load by 20\% does so for 0.3\%. Autothrottle does not
admit or reject allocations. Instead, its policy maps the load to a
throttling target, and a higher target means less CPU. We compare pairs
of load levels and find that, in 19--25\% of the pairs, the policy picks
a higher target, and thus less CPU, for the higher load. These decisions
contradict basic queueing behavior, yet nothing in either controller
exposes them\cite{galileo}.

Therefore, to notice its own gaps, a controller needs an explicit system
model, whose predictions can be compared with measurements and whose
properties can be checked. It needs to forecast the load separately
from the allocation decision, so that its decisions do not push it
outside the data it was trained on. Learned components can still
propose allocations, but the explicit model must decide which ones are
allowed\cite{simplex,shielding}.

\vspace{2pt}
\noindent \textbf{Q4: Can fixed rules close a model gap?}
Once a gap is detected, the controller must close it. A simple approach
is a fixed rule, such as giving more CPU to the services whose latency
rises. However, Figure~\ref{fig:motivation-strip} shows that this
reaction fails under W4, since no amount of CPU can compensate for a
slow link. The right reaction depends on the cause of the gap. Moreover,
the last column of Table~\ref{tab:conditions} shows that closing the
gaps requires changes of different kinds. W1 requires a per-type load
forecast and latency model. W3 requires a new observation, the frequency
of each node. W4 requires a new action that routes traffic away from the
slow link. A fixed set of rules cannot anticipate all such changes.

\begin{figure}[h]
\vspace{-1mm}
  \centering
  \includegraphics[width=0.9\columnwidth]{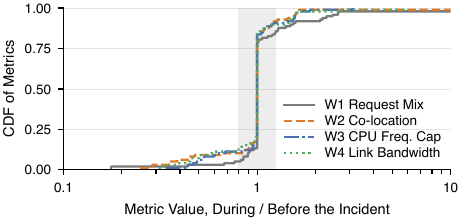}
  \vspace{-3mm}
  \caption{Distribution of the change in each monitored metric when a
  runtime condition starts, measured as the metric's value during the
  condition divided by its value before.}
  \label{fig:metric-shift}
  \vspace{-2mm}
\end{figure}

Finding the cause is also hard. Figure~\ref{fig:metric-shift} shows,
for each condition, the distribution of how much each monitored metric
changes when the condition starts. Under every condition, about one in
five metrics changes by more than 25\%, and 6--11\% of the metrics
change by more than 2$\times$. Moreover, the four distributions nearly
overlap. Hence, the size of a change does not reveal which condition
occurred, let alone which feature the model is missing. Identifying the
cause requires relating the changed metrics to the assumptions of the
controller's model, and then changing the controller's code
accordingly. Today, experts perform this task by hand, which takes a
long time\cite{rcacopilot,openrca}.

Thus, closing a model gap requires reasoning over the controller's
code, its system model, and monitoring data. LLM agents can
perform such reasoning~\cite{alphaevolve,adrs,funsearch,stratus}. However, it 
takes tens of seconds to diagnose a gap, and longer to change and
validate the controller, while violations begin a few seconds after a
condition starts. Hence, the controller needs a fast response that
protects the SLO while the gap is being closed.

\begin{figure*}[t]
  \centering
  \includegraphics[width=0.95\textwidth]{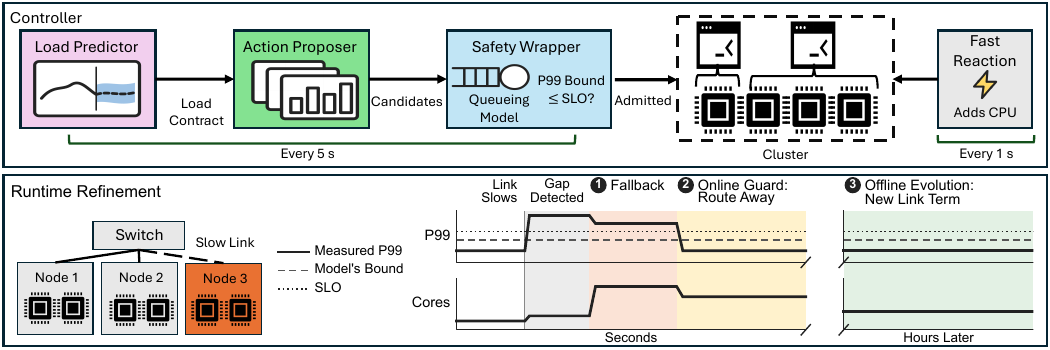}
  \vspace{0mm}
   \caption{Overview of \emph{Idunn} and its response to one model gap. The timeline at the bottom is schematic.}
  \label{fig:overview}
  \vspace{-2mm}
\end{figure*}

\vspace{2pt}
\noindent \textbf{Summary.} State-of-the-art controllers violate the SLO when the
real system departs from their system model. Modeling in
advance every property of the real system that might affect latency is
impractical. Hence, a controller's system model should grow at runtime.
To know when its model must grow, the controller needs an explicit
system model, whose predictions can be compared with measurements, and
a load forecast that is separate from its allocation decisions. Once a
gap is detected, the controller needs a fast response that protects the
SLO, and a reasoning agent that identifies the missing feature and
extends the controller to account for it.

\vspace{-2mm}
\section{Idunn: Growing System Model at Runtime}
\label{sec:design}
\vspace{-1mm}

Based on our insights, we
propose \emph{Idunn}, a framework that grows the system model of a
resource controller at runtime. 
Figure~\ref{fig:overview} shows the two parts of Idunn: a controller
and a runtime refinement layer.
The controller manages resources across services' replicas and it  
runs in two loops. Every 5\,s, the control
loop computes a new allocation. In this loop, the load predictor
forecasts the load of the next period, the action proposer proposes
candidate allocations, and the safety wrapper admits only a candidate
whose latency bound, computed by an explicit system model, meets the
SLO. Every second, the fast-reaction loop gives more resources to the
services that need them immediately, without waiting for the next
decision. In this paper, we use the CPU quota of each service as the
main resource, but the design applies to any resource that the system
model covers, such as memory or network bandwidth.

Controller decisions  rest on two explicit assumptions.
First, the real load stays within the forecast plus a burst headroom.
Second, the resources behave as the system model says. The runtime
refinement layer monitors these assumptions. When one of them no longer
holds, the system model does not match the real system, and Idunn has
detected a model gap. Idunn then responds in three steps. First, it
immediately falls back to a generous allocation (step 1 in Figure~\ref{fig:overview}). Then, within
seconds, the \emph{online guard} diagnoses the gap and applies a
targeted fix, such as routing traffic away from a slow replica (step
2). Finally, over hours, \emph{offline evolution} fixes the part of the
controller that caused the gap, e.g., by extending the system
model with a missing feature, and replaces the old controller with the
evolved one (step 3). Hence, the controller grows when the real
system reveals an important gap in it.

\vspace{-2mm}
\subsection{Controller Structure}
\label{sec:design-controller}
\vspace{-1mm}

To dynamically grow its system model, a controller must notice
when the model is wrong. Today's learned controllers cannot do so for
two reasons. First, they predict latency from inputs that include their
own past allocations.
Second, their system model is
hidden in the weights of a neural network, so predictions cannot be
compared with measurements and  properties cannot be checked.
Idunn's controller solves both.  It forecasts the load
separately from the allocation decision and makes system model
explicit. It has four components.

\vspace{2pt}
\noindent \textbf{Load Predictor.} Load predictor forecasts the request rate
of each request type
for the next 5\,s,
based on the recent
history. It is a neural network trained on historical traces.
Its inputs never include
the controller's allocations. Hence, the controller's decisions
cannot push the predictor outside its training data.
To mitigate mis-predictions,
the controller plans
for an upper limit on the load, i.e., the
\emph{load contract}: load forecast
plus a headroom of 10\%. Every later decision of the controller
assumes that load is within the contract.

\vspace{2pt}
\noindent \textbf{Action Proposer.} 
An allocation sets each service's resources (e.g., CPU quota), and evolution can add new knobs such as routing weights.
Checking one allocation with
the system model takes 50--100\,ms, so the controller cannot check every
allocation before its decision deadline.
Hence, the action
proposer selects a few candidates, and orders them from the most to the
least efficient, so that the first safe candidate is also cheap.
This keeps the search fast and feasible within the
control period.
The proposer can be learned or rule-based. In our implementation, it is
a small neural network. It is trained offline on candidates that the
system model, described next, has labeled as safe or unsafe. The
proposer only decides which candidates are tried first. An unsafe
candidate is rejected later. Hence, an error of the proposer costs
efficiency, not safety.

\vspace{2pt}
\noindent \textbf{Safety Wrapper.}
The learned components can
be wrong on inputs that their training data does not cover. Hence, the
safety wrapper decides which allocation is
safe. Its goal is to bound the P99 latency of a candidate allocation at
the load contract, for any load and allocation, including ones never
seen before. To this end, it holds an explicit system model, which
derives latency from how the application works.

A request of type $c$ travels through a
chain of services, and needs CPU time $s_{c,r}$ on the replica $r$ of a given service (values calibrated on the cluster). The wrapper
checks a candidate in two steps. First, a closed-form screen rejects the
candidate if any replica is overloaded, i.e., if the CPU time that
requests demand from a replica reaches its quota:
$\sum_c \lambda_c s_{c,r} \geq q_r$. $\lambda_c$ is the load
contract of type $c$, i.e., the highest request rate that the controller
plans for, so $\lambda_c s_{c,r}$ is the CPU time per second that
requests of type $c$ demand from $r$, and $q_r$ is the CPU quota of $r$.
If the system model includes network links, the wrapper screens each
link in the same way, by comparing the bytes per second that requests
send over it with its bandwidth.

Second, a fluid simulation computes the
bound. Like fluid models in queueing theory, it treats the remaining
work of each request as a continuous quantity that drains at the rate
at which the request is served. It sends the requests of each type at
their load contract
along their paths, and each replica shares its quota among the $n_r$
requests that it holds, so each request is served at rate
$\min(1, q_r/n_r)$. The simulation also models the CPU throttling of
quotas below one core. For each type, one request with P99 work takes
the slowest replica of every service, and the bound is its latest
completion time over several alignments of the arrivals. Simulating one
candidate takes 50--100\,ms. The wrapper admits the first candidate
whose bound meets the SLO. If none does, it raises the resources of all
services step by step until the bound meets the SLO, and otherwise
applies a generous default allocation.

An explicit model states the controller's assumptions about the
system, which brings two benefits. First, the assumptions can be
compared with the real system. The measured P99 should never exceed the
bound, so a violation reveals a model gap. Second, the model can be
checked against basic properties of the real system, e.g., that fewer
resources or a higher load never make a service faster. A solver can
prove such properties for a set of equations, but not for the weights
of a neural network. Idunn uses the first benefit to detect model
gaps, and the second to validate the model when it grows.

\vspace{2pt}
\noindent \textbf{Fast Reaction.} Between two
control loops, a burst can exceed the load contract. Hence, every
second, the fast reaction gives more resources to any service whose
arrival rate exceeds its contract, without waiting for the next
allocation. It never takes resources away, so it is always safe.

Overall, in Idunn, the learned components decide what to
try, and the explicit model decides what is allowed. Hence, a learned
component that faces inputs outside its training data can propose an
unsafe allocation, but cannot apply it.

\vspace{-2mm}
\subsection{Model-Gap Detection}
\label{sec:design-detect}
\vspace{-1mm}

Idunn cannot watch for the cause of a gap directly, as it does not
know in advance what will go wrong. A detector that looks for specific
conditions, e.g., a slow link, misses conditions that its
designers did not anticipate. Hence, Idunn takes another
approach. Instead of looking for causes, it checks whether the system
still behaves as the model assumes. Whatever the cause is, if it affects latency,
the system eventually stops behaving as the model
says. Thus, a few checks on the model's own assumptions cover an open
set of causes.

Idunn checks four assumptions behind every bound. They fall into two
groups, which match the two parts of each decision. The first group
checks the load forecast: (1) each request type arrives within its load
contract, and (2) the load of each service stays within the range where
the model was calibrated. The second group checks the admitted
allocation, which depends on both the forecast and the proposer: (3)
the measured P99 latency stays below the bound, and (4) the queue of
each service drains within one control period. The two groups also
point to different problems. A failure in the first group means that
the load is not what the controller planned for. In contrast, a failure
in the second group while the first group holds means that the system
responds to the allocation differently than the model predicts, which
is the sign of an error in the system model, such as a missing
feature. For example, a slow link does not
change the arrival rate of any service, so the first group holds.
However, the requests that cross the slow link take longer than the
bound allows, so check (3) fails, although the model knows nothing
about links.

A detector must ignore noise. A single failed check is often a
short burst, which the fast reaction absorbs. Hence, Idunn declares a
model gap only when a check fails repeatedly.
Once Idunn declares a gap, its bounds can no longer be trusted. Hence,
it falls back to a generous allocation. 
The fallback wastes resources, and it does not help when
resources are not the bottleneck, as with a slow link. However, it
limits SLO violations during the few seconds that the online guard
needs to locate the gap.

\vspace{-2mm}
\subsection{Diagnosis with the System Model}
\label{sec:design-diagnose}
\vspace{-1mm}

Detection tells Idunn that its system model is wrong.
However, Idunn also needs to know where and why.
It needs the
location of the gap, which is a node or a replica, within seconds, to
apply a targeted fix. It needs the cause of the gap, which is the part of the controller
that is wrong, to fix the controller. The obvious source of both
answers is the monitoring data. However, the cluster monitors thousands
of metrics, and a runtime condition changes many of them at once.
Moreover, different conditions change the metrics in similar ways.
For example, a CPU frequency cap and a co-located job both make the
services on one node use more CPU and respond more slowly.
Hence, the size of a change does not point to the cause, and neither a
human nor an LLM agent can find it quickly by scanning the raw data.

Idunn's idea is to search the data with the system model. What
matters is
if the change
contradicts the model. For example, when the load doubles, the CPU
usage of many services also increases. However, the model predicts
this rise from the load, so these services are not suspicious. In
contrast, under a frequency cap, the services on the capped node use
more CPU than the model expects at their measured load. These
services contradict the model, so they point to the capped node.

\begin{figure}[h]
\vspace{0mm}
  \centering
   \includegraphics[width=\columnwidth]{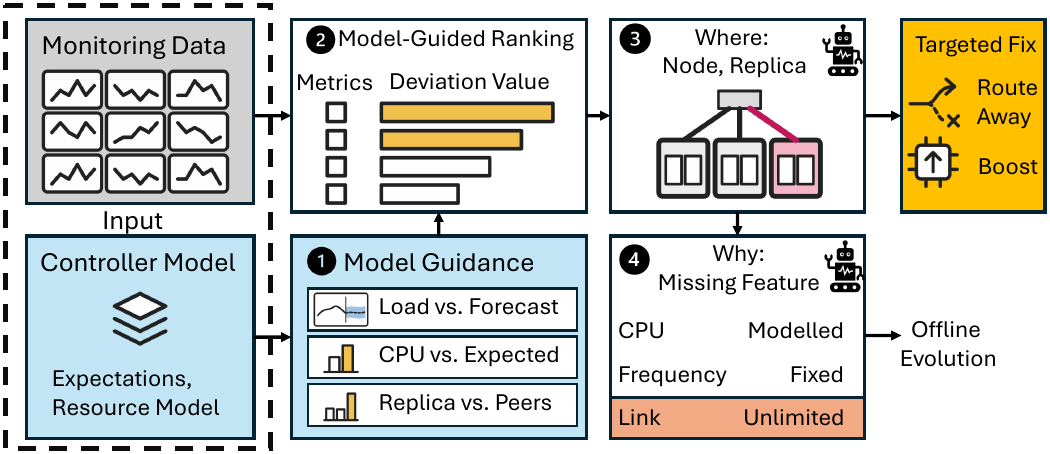}
  \vspace{-4mm}
  \caption{Diagnosis of a model gap with the system model.}
  \label{fig:workflow_diagnosis}
  \vspace{-2mm}
\end{figure}

As Figure~\ref{fig:workflow_diagnosis} shows, Idunn applies this idea
in three steps. 
First, it ranks the monitoring
data by how strongly each component contradicts the model. Second, it
follows the calls between services to find the service where the gap
originates. Third, an LLM agent identifies the cause of the gap.

\vspace{1pt}
\noindent \textbf{Residual-Based Ranking.} Idunn turns the model's
expectations into three \emph{residuals}, each of which measures how far
the system departs from one expectation. The load residual compares the
arrival rate of each request type with its forecast. The resource
residual compares the resource usage of each container with the usage
that the model expects at the measured load. The replica residual
compares the latency of each replica with the latency of the other
replicas of the same service, which should be similar. Each
residual exposes a different kind of gap. A frequency cap makes a
container use more resources than expected, while a slow link makes a
replica slower without changing its resource usage. Each residual is a
ratio to its expected value, so Idunn ranks all components on one
scale. Idunn sorts the containers and replicas from the largest residual to
the smallest, and lists the raw metrics of each one under it. Hence,
the agent that reads this list starts with the components that
contradict the model the most. In our experiments, the agent locates
the gap in 92\% of the cases with this list. When the components are
instead sorted by how much their metrics changed, it locates only
68\%, and when they are not sorted at all, only 60\%. 

\vspace{1pt}
\noindent \textbf{Call-Graph Attribution.} A gap in one service often
shows up in others, since services call each other. A slow service
makes its callers slow too, since they wait for its responses.
Conversely, a starved service sends less work to the services it
calls, so they look underloaded. Hence, Idunn follows the
calls from the front end, and attributes the gap to the deepest service
with a large residual whose callees have none.
For
example, a slow replica of the post-storage service raises the latency
of the home-timeline service, which calls it. Idunn attributes the gap
to post-storage, and not to home-timeline. 

\vspace{1pt}
\noindent \textbf{Cause Identification.} Once the gap is located, an
LLM agent identifies its cause. The cause can lie in different parts of
the controller. The load forecast can be wrong. A parameter of the system model can be outdated,
for
example when a new software version changes the CPU time of a request.
Finally, the system model can miss a feature entirely, such as a slow
link. The detection checks already narrow down the cause. A failed
forecast check points to the load predictor, whereas a failed
allocation check under a correct forecast points to the system model.
However, within the system model, telling an outdated parameter from a
missing feature is harder.

Finding the right metric is not enough. The agent must also know whether that metric explains the
latency, which requires knowing what the controller can and cannot see.
Hence, Idunn gives the agent a \emph{resource model}, which lists the
resources that the controller observes, the ones that it does not
observe, and how latency should respond to each. The agent then reasons
by elimination. If the latency exceeds the bound and no observed
resource explains it, the cause must be a factor that the controller
does not observe. The agent confirms which factor it is with
read-only queries to the affected node, such as its current CPU
frequency or its network counters. To test this design, we give the
agent six monitoring windows, each recorded during a runtime condition.
With the resource model, the agent names the correct cause in all six.
With the baseline controllers, which have no resource model, it names
the correct cause in only two, even though it queries the relevant
metric in most cases. Without a resource model, the agent sees the
measured value, for example a lower CPU frequency, but cannot tell
whether this value explains the extra latency, or whether the
controller already accounts for it.

Diagnosis makes two outputs: location of the gap (a node or replica) and its cause (part of the
controller that is wrong, e.g., an inaccurate load forecast or a
missing feature). The location  is enough to protect
SLO: e.g., if one replica is slow, Idunn routes traffic
away from it within seconds, without knowing why it is slow. The cause
is needed to make the controller handle the condition efficiently,
which takes longer. 

\vspace{-2mm}
\subsection{Online Guard}
\label{sec:design-online}
\vspace{-1mm}

Once diagnosis locates the gap, Idunn must quickly protect the SLO at that
location. This is hard for three reasons. First, the
cause of the gap is unknown and the system model does not
describe it. Second, an LLM agent chooses the fix and its diagnosis can
be wrong. Third, there is no time to validate the
controller's code changes. Hence, an online fix must meet two requirements. It
must work without a model of the new factor, and a wrong fix must not
make the controller unsafe.

Idunn meets the first requirement with a principle that we call the
\emph{safe extreme}. Online, Idunn moves routing and resources only to
an extreme, which needs no model of the new factor. It either sends no
traffic to a replica, or gives a service generous resources. For
example, Idunn does not need to know how slow a link is to stop sending
traffic over it. Points in between are more efficient, but they need a
model of the new factor. Hence, Idunn leaves them to offline
evolution.

Idunn meets the second requirement by limiting what the agent can do.
The agent cannot change the controller's code online. Instead, it chooses an action from a fixed \emph{action contract} (Table~\ref{tab:contract}) and applies it to the replica or container
that diagnosis located. \emph{Route Away} handles gaps in which the
bottleneck is a resource that the controller does not allocate, such as
a slow link. It moves all traffic of the
located replica to the other replicas of the same service, and gives
more resources to the replicas that take it over. \emph{Boost} handles a
container that needs more resources than the model expects, such as one
on a node with a CPU frequency cap or a co-located job. It raises the
resources of the located container by its resource residual, times a
margin. The residual is measured, so \emph{Boost} needs no model of the
new factor. For example, if a
container uses 1.5$\times$ the CPU that the model expects at its
measured load, \emph{Boost} raises its CPU quota by more than 1.5$\times$.

\begin{table}[h]
\vspace{0mm}
\centering
\footnotesize
\setlength{\tabcolsep}{4pt}
\renewcommand{\arraystretch}{1.1}
\caption{Action contract of the online guard.}
\vspace{-3mm}
\label{tab:contract}
\begin{tabular}{@{}>{\raggedright\arraybackslash}p{0.17\columnwidth}
                >{\raggedright\arraybackslash}p{0.40\columnwidth}
                >{\raggedright\arraybackslash}p{0.34\columnwidth}@{}}
\toprule
\textbf{Action} & \textbf{What it does} & \textbf{How it is applied} \\
\midrule
\emph{Route Away} & Moves all traffic off the located replica, and gives more
resources to the replicas that take it over & As a constraint on the
next decision, checked by the safety wrapper \\
\midrule
\emph{Boost} & Raises the resources of the located container by its resource
residual $\times$ a margin & In the fast-reaction loop, which only adds
resources \\
\bottomrule
\end{tabular}
\vspace{0mm}
\end{table}

Moreover, neither action bypasses the controller. \emph{Route Away} becomes a
constraint on the next decision. Hence, the action proposer only
proposes allocations that avoid the located replica, and the safety
wrapper still checks each of them. If the other replicas cannot take
over the traffic within the SLO, the wrapper raises their resources step
by step. 
\emph{Boost} runs in the fast-reaction loop, which
only adds resources, so it cannot make an admitted allocation unsafe.
Finally, every action expires after a timeout unless the online guard
renews it, which it does only while the diagnosed condition persists.
Hence, a wrong fix cannot stay in place, and the controller returns to
its own decisions once the condition ends.

Overall, the online guard trades efficiency for safety. It protects the
SLO without knowing the cause of the gap, but at the safe extreme it
uses more resources than needed. Recovering this efficiency requires
fixing the cause. 

\vspace{-2mm}
\subsection{Offline Evolution}
\label{sec:design-offline}
\vspace{-1mm}

The online guard protects the SLO at the safe extreme, which wastes
resources. To recover efficiency, the controller must handle the
condition. Hence, Idunn changes the part of the controller that
diagnosis identified as the cause of the gap. An LLM coding agent
writes this change, based on the diagnosis and the records of the
cluster around the gap. However, the agent can be wrong, and a wrong
change to the controller can violate the SLOs. Hence,
Idunn applies the same idea as in its controller. The agent only
proposes changes, and independent checks decide
which change is deployed.

\begin{figure}[h]
\vspace{0mm}
  \centering
  \includegraphics[width=0.93\columnwidth]{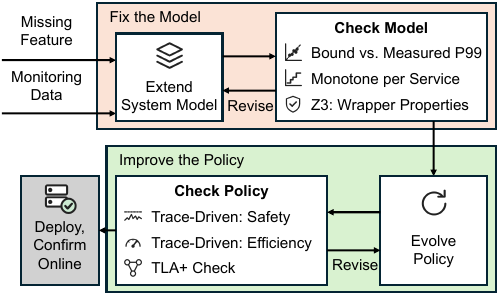}
  \vspace{0mm}
  \caption{Offline evolution of the controller.}
  \label{fig:offline}
  \vspace{-3mm}
\end{figure}

The agent makes the smallest change that closes the gap. A smaller
change has less to validate, and it is less likely to break what
already works. Moreover, the system model grows only as much as the gap
requires, so its cost stays proportional to the conditions that the
system has actually faced. The agent tries changes in increasing order
of scope: (1) change only the algorithm of a component, (2) add an
observation and the corresponding term to the system model, (3) add an
action, and (4) redesign several components together for efficiency.
The cause of the gap decides how far the agent must go. An outdated
parameter needs only new parameter values, and an inaccurate forecast
needs a change to the load predictor. In contrast, a missing feature
needs at least a new observation and a new model term. As
Figure~\ref{fig:offline} shows, the agent applies each change in two
phases. First, it repairs the system model, and second, it evolves the
policy under the repaired model. Each phase ends with its own checks.
The agent stops at the first change that passes the checks of both
phases.

\vspace{0pt}
\noindent \textbf{Model Repair.} Agent first repairs the system model. Policy changes are 
checked against the model, so a wrong model would approve a wrong
policy. For an outdated parameter, the agent re-estimates the parameter
from the records around the gap. For a missing feature, it adds the
missing observation and its effect on the bound. 
For example, for the
slow link, it adds the bandwidth of each replica's link as
an observation, and adds a link term to the latency of the requests. The agent estimates the new parameters from the records.
When the records cannot identify a parameter, the agent collects more
data with targeted cluster probes. 
Two checks 
validate the repaired model. First, the model must match the real
system. On held-out records, the bound must never fall below the
measured P99. Second, the model must respect basic properties of the
real system, e.g., the bound of a service never decreases when
its load grows or its resources shrink.

The Z3 solver~\cite{z3} proves such properties for the
closed-form parts of the model, i.e., the overload screen and the
slowdown factors that evolution adds for capped or co-located nodes. For
example, if the screen admits an allocation, it also admits it with less
load or more quota, and a worse node never turns a rejection into an
admission. These proofs hold for every load and allocation.  
The agent rewrites
the equations as Z3 formulas, and Idunn checks that the formulas and the
code agree on 10k inputs. The simulation is
too complex for Z3, so Idunn tests it instead. For many states and
allocations, it makes one service worse, e.g., by cutting its quota, and
checks that no request then spends less time at that service. 
If a check fails, the
agent revises the model.

\vspace{1pt}
\noindent \textbf{Policy Evolution.} Under the repaired model, the agent
evolves the policy, which consists of the load predictor and the action
proposer. For example, online, \emph{Route Away} sent no traffic to the
slow replica. With the link term, the model can now bound the latency
of a partial share of the traffic. Hence, the agent adds a learned
routing policy to the proposer, which can send part of the traffic to
the slow replica, together with re-routing that sets up the new route
before it removes the old one. Two checks validate the new policy.
First, a replay of recorded traces against the repaired model checks
that the policy is safe, and that it uses fewer resources than the
current controller.
Second, a TLA+~\cite{tla} model checks the
actuation logic against a fixed list of safety properties.
Currently, the model checks two properties, but can be extended further.  
First, a container never receives less CPU
than the wrapper certified for the routing in effect. Hence, the
controller never switches the routing before the CPU that the new
routing needs is in place. Second, each request type is routed only to
replicas that can serve it within the SLO. The router divides the
traffic with one set of weights for all types, so a replica behind a
slow link may serve light requests in time, but not heavy ones. The
agent writes the TLA+ model from the controller's code, but cannot
change the properties. If a check fails, the agent revises the policy. 

\vspace{1pt}
\noindent \textbf{Deployment.} The offline checks hold only for the
loads and conditions that the records cover. Hence, Idunn confirms the
evolved controller online before it replaces the current one. It
performs a few confirmation runs, which stop at the first failure. Once
the runs succeed, the evolved controller replaces the current one. The
gap is now closed, so the online guard stops renewing its actions, and
the evolved controller reclaims the extra resources. Idunn records
each version with its parent version, the diagnosis, the data, and the
failed attempts. Hence, every change can be audited and rolled back.

\vspace{-4mm}
\section{Evaluation}
\label{sec:evaluation}
\vspace{-2mm}

\label{sec:methodology}

\vspace{1pt}
\noindent \textbf{Cluster.} We run our experiments on a cluster of Dell
PowerEdge R740 nodes\cite{chameleon}. Each node has two 12-core Intel Xeon Gold 6126
CPUs at 2.6\,GHz (48 hardware threads), 192\,GB of memory, and 10\,Gb
Ethernet. By default, the applications run on 10 nodes, with 480
hardware threads in total. Load generator and controller run on separate nodes. In the sensitivity analysis, we
also use 5, 15, and 20 nodes.

\vspace{1pt}
\noindent \textbf{Applications.} We run three microservice applications
from DeathStarBench~\cite{deathstarbench}: SocNet, HotelR, and MediaM. Their P99 latency SLOs are
500\,ms, 100\,ms, and 60\,ms, respectively.

\vspace{1pt}
\noindent \textbf{Workloads.} We drive the
applications with five public Azure traces~\cite{azure-trace}. Each run
lasts 200\,s. Between 50\,s and 170\,s, we introduce one of the four
runtime conditions: a shift in the request mix toward request types
that need more CPU (W1), CPU-intensive jobs co-located on one node
(W2), a CPU frequency cap on one node (W3), and a bandwidth limit on
one network link (W4). None of the original controllers models any of
these conditions. 

\vspace{1pt}
\noindent \textbf{Baselines.} We compare \emph{Idunn} with two
state-of-the-art resource controllers. \emph{Sinan}~\cite{sinan} uses a convolutional neural network
(CNN) with 34k parameters and an XGBoost model\cite{XGBoost} to predict whether a
candidate allocation will violate the SLO. \emph{Autothrottle}~\cite{autothrottle} sets a CPU
throttling target for each service with a learned policy, and adjusts
the CPU quota of each service to meet its target.
\emph{Idunn}'s offline evolution is not tied to its own controller
structure. Hence, we also apply it to the two baselines. We call the resulting
controllers \emph{evolved Sinan} and \emph{evolved Autothrottle}.
During evolution, they receive the same observations and the same
diagnosis as \emph{Idunn}. Hence, comparing \emph{Idunn} with them
isolates the benefit of \emph{Idunn}'s controller structure. Finally, \emph{initial Idunn} is \emph{Idunn}'s controller before any
evolution and without the online guard.

\begin{figure*}[t]
  \centering
  \includegraphics[width=0.95\textwidth]{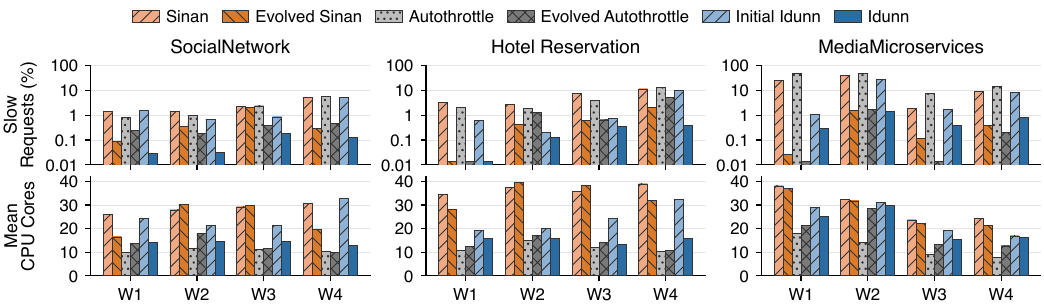}
  \vspace{0mm}
  \caption{Slow requests (logscale) and mean CPU cores of the controllers under the
  four runtime conditions.}
  \label{fig:main}
  \vspace{-2mm}
\end{figure*}

\begin{figure*}[t]
  \centering
  \includegraphics[width=0.95\textwidth]{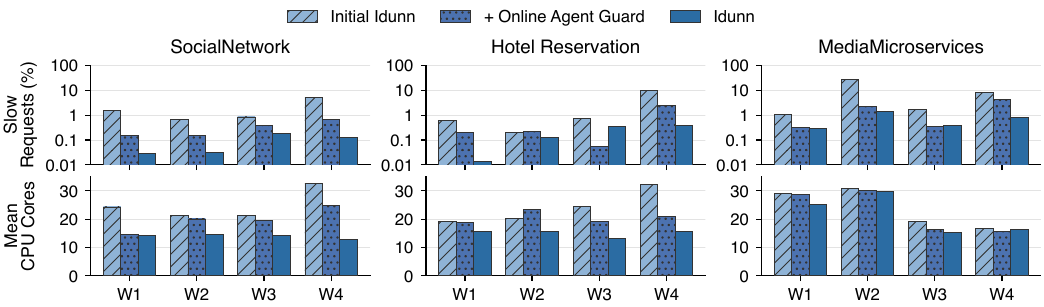}
  \vspace{0mm}
  \caption{Slow requests and mean CPU cores of \emph{Idunn} after each step of
  its response to a model gap.}
  \label{fig:stages}
  \vspace{-3mm}
\end{figure*}

\vspace{1pt}
\noindent \textbf{Implementation.} 
Load predictor is a
neural network with 24k parameters, and one forecast takes
6\,ms. Action proposer is a neural network with 23k parameters,
which scores a fixed list of candidate allocations in less than 1\,ms.
Initially, action proposer allocates CPU quota and, as new runtime conditions appear, it augments action space with new mechanisms, e.g., network-aware load balancing. 
Predictor is trained on
historical traces, and proposer on states that safety wrapper
labels as safe or unsafe. 
Safety wrapper is a
closed-form screen and a fluid simulation, whose parameters, such as the
CPU time of a request at each service, are calibrated on the cluster. In
our prototype, we run the Z3 and TLA+ checks offline on the evolved
controllers.
All LLM agents use Claude Opus~5.5.

\vspace{1pt}
\noindent \textbf{Metrics.} We report the fraction of \emph{slow
requests}, i.e., the requests that fail or exceed the SLO, and the mean
number of CPU cores allocated to the application. For each application
and condition, we compute the fraction of slow requests over all the
requests of the runs with all traces.

\vspace{-3mm}
\subsection{Effectiveness of Idunn}
\vspace{-1mm}

\noindent \textbf{1. Performance and Resource Efficiency.}
Figure~\ref{fig:main} shows the fraction of slow requests and the
mean number of allocated CPU cores across systems. 
Original controllers, including \emph{initial Idunn}, have many slow
requests under most conditions, as none of them models the
conditions. Compared to \emph{Sinan} and \emph{Autothrottle},
\emph{Idunn} reduces the fraction of slow requests by 27$\times$ and
37$\times$ on average, respectively. Moreover, it uses 46\% fewer cores
than \emph{Sinan}, the more accurate of the two.
\emph{Autothrottle} uses fewer cores than \emph{Idunn}, but it reacts
only after the latency rises, so it violates the SLO much more often.

\emph{Idunn}'s evolution improves every controller. However, \emph{Idunn} still outperforms
the evolved baselines. Compared to \emph{evolved Sinan} and \emph{evolved
Autothrottle}, \emph{Idunn} reduces the fraction of slow requests by
1.9$\times$ and 2.6$\times$, respectively, and it uses 41\% fewer cores
than \emph{evolved Sinan}. \emph{Evolved Sinan} reaches few slow requests by
allocating many cores. \emph{Evolved
Autothrottle} uses as many cores as \emph{Idunn}, but has more
slow requests. 
It does not
forecast the load, so it often picks a low CPU quota right before the
load rises. On MediaM, all three controllers keep slow requests below 1\% (except with W2).

\vspace{1pt}
\noindent \textbf{2. Ablation Study.}
Figure~\ref{fig:stages} breaks down \emph{Idunn}'s response to a model
gap. For each application and condition, it shows \emph{initial Idunn},
\emph{initial Idunn} with the online guard, and the controller after
offline evolution (\emph{Idunn}). The online guard reduces the fraction
of slow requests by 3.9$\times$ on average, before any evolution takes
place. In 9 of the 12 cases, it keeps slow requests at or below 0.7\%,
but in the other three, they stay above 1\%. Moreover, the guard only
moves resources and routing to the safe extreme, so it does not reduce
the cores, and sometimes raises them. Offline evolution then closes the
gap. It reduces slow requests further and reclaims the extra resources.
Only on HotelR and MediaM under W3 do slow requests rise slightly after
evolution. We explain the cause when we analyze the safety wrapper.

\begin{figure}[h]
\vspace{0mm}
  \centering
  \includegraphics[width=0.95\columnwidth]{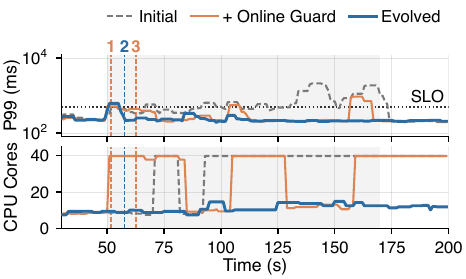}
  \vspace{0mm}
  \caption{One repair on SocNet under W4: first encounter of the slow
  link, and its recurrence after evolution.}
  \label{fig:repair}
  \vspace{-4mm}
\end{figure}

\vspace{1pt}
\noindent \textbf{3. One Repair, End to End.}
Figure~\ref{fig:repair}
shows one run of SocNet under W4 with \emph{initial Idunn}, with
\emph{initial Idunn} plus the online guard when the slow link first
appears, and with \emph{Idunn} when the slow link recurs after
evolution. With the guard, \emph{Idunn} detects the gap 1.7\,s after the
link slows down, and falls back. 11\,s later, the guard routes traffic
away from the slow replica. Slow requests drop from 6.5\% to 0.9\%, but
the guard holds 27 cores. At 156\,s, the guard's action expires before
the guard renews it, so \emph{Idunn} falls back again. Hence, the guard
is only a stop-gap. Evolution adds a per-replica link observation and a
link term to the bound. When the link slows down again, \emph{Idunn}
detects it and re-routes within 8\,s, with 0.08\% slow requests and 11
cores.

Moreover, a new repair keeps the earlier ones. The controller that
combines the repairs of all four conditions keeps slow requests at or
below 0.004\% under W1--W4 on SocNet, compared to 0.03--0.19\% for the
controllers evolved for each condition alone, with at most 0.9 more
cores.

\vspace{-2mm}
\subsection{Characterizing Idunn's Operation}
\vspace{-1mm}

\noindent \textbf{1. Load Predictor.} The efficiency of a controller depends on the accuracy of its load predictor. We train the
load predictor on one set of traces, and test it on a different set. Load exceeds the load contract in only 5\% of the 5\,s windows, and in
9\% of the windows right after a load rise. In contrast, a predictor
that forecasts the current rate with the same headroom exceeds its
contract in 81\% of these windows. Moreover, \emph{Idunn}'s contract is
only 3--6\% above the actual load on average, so it does not avoid
violations by forecasting a high load, which would waste resources.
Under the runtime conditions of our main experiments, the load exceeds
the contract in 6.5--9\% of the windows, where the fast reaction quickly
adds resources.

\begin{figure}[h]
\vspace{-2mm}
  \centering
  \includegraphics[width=\columnwidth]{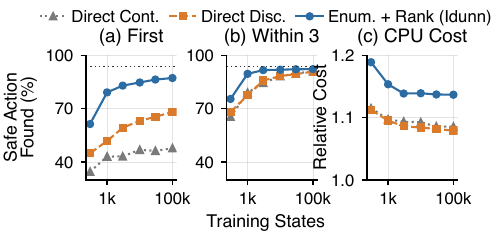}
  \vspace{-5mm}
  \caption{Accuracy and cost of different action proposers as a function
  of the number of training states.}
  \label{fig:proposer}
  \vspace{-1mm}
\end{figure}

\vspace{1pt}
\noindent \textbf{2. Action Proposer.} Figure~\ref{fig:proposer} compares \emph{Idunn}'s action
proposer, which scores a fixed list of candidate allocations, with two
neural networks that output an allocation directly, as continuous
values\cite{firm} or as discrete levels. \emph{Idunn}'s first proposal is safe in
87\% of states, compared to 68\% and 48\% for the other two designs
(a). Hence, the safety wrapper usually checks only one candidate per
decision. With three proposals, all designs find a safe allocation in
91\% of the states (b). \emph{Idunn} only
proposes candidates that it is confident are safe, so its safe proposal
uses 14\% more CPU than the cheapest safe allocation, compared to
8--9\% for the other designs (c). All designs improve little beyond 10k
training states.

\begin{figure}[h]
\vspace{0mm}
  \centering
  \includegraphics[width=0.95\columnwidth]{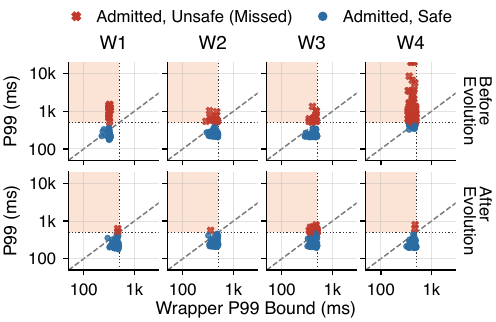}
  \vspace{-2mm}
  \caption{Latency bound of safety wrapper vs. measured P99
  latency of allocations that \emph{Idunn} admits on SocNet,
  before and after evolution. Each point is an admitted allocation.}
  \label{fig:wrapper-online}
  \vspace{-1mm}
\end{figure}

\vspace{1pt}
\noindent \textbf{3. Safety Wrapper.} Figure~\ref{fig:wrapper-online} plots, for each allocation
that \emph{Idunn} admits on SocNet, the bound of the safety wrapper
against the measured P99 latency, before (top) and
after (bottom) evolution. Points in the shaded area are unsafe
allocations that the wrapper admitted. Before evolution, the wrapper
does not see the runtime conditions. For example, under W1, the bound
stays the same while the measured latency rises by up to 5$\times$,
since the model assumes that all requests cost the same CPU. After
evolution, the wrapper admits very few unsafe allocations, except under
W3. There, the violations are marginal, with a P99 latency of
506--793\,ms for an SLO of 500\,ms. The reason is that the records contain too
little data to calibrate the new frequency term. This also explains the
slight rise in slow requests under W3 after evolution in
Figure~\ref{fig:stages}.

\begin{figure}[h]
\vspace{0mm}
  \centering
  \includegraphics[width=0.93\columnwidth]{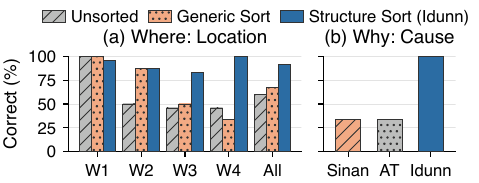}
  \vspace{0mm}
  \caption{Accuracy of the diagnosis: correct location of the gap (a)
  and correct cause (b).}
  \label{fig:diagnosis}
  \vspace{-3mm}
\end{figure}

\vspace{1pt}
\noindent \textbf{4. Diagnosis.} Figure~\ref{fig:diagnosis} shows how often the agent locates
the gap (a) and names its cause (b). To locate the gap, the agent reads
the monitoring data of one window, either unsorted, sorted by how much
each metric changed, or sorted by the residuals of \emph{Idunn}'s
system model. With the residuals, it locates 92\% of the gaps, compared
to 68\% and 60\% for the other two orders. The difference comes from W3
and W4, which affect one node or one link, but change the metrics of
many services. To name the cause, the agent explains six monitoring
windows of 45\,s for each controller. With \emph{Idunn}'s resource
model, it names the correct cause in all six windows, but with
\emph{Sinan} and \emph{Autothrottle} in only two. With the baselines,
the agent often queries the right metric, but it cannot tell whether
the measured value explains the latency.

\vspace{1pt}
\noindent \textbf{5. Overhead.}
A control-loop decision takes 1.12\,s at the median with 10 nodes, and
1.26\,s with 20 nodes, well within the 5\,s control period. Most of this
time goes to collecting the metrics (1\,s), while the load predictor,
the action proposer, and the safety wrapper together take only
$\sim$100\,ms. When a model gap appears, the online guard acts 10--15\,s
after the gap is declared, mostly waiting for the LLM. Offline evolution
takes up to 3 hours per round, off the critical path, and consumes
$\sim$2\,M input tokens, most of them cached.

\vspace{-2mm}
\subsection{Sensitivity Analysis}
\vspace{-1mm}

\begin{figure}[h]
\vspace{0mm}
  \centering
  \includegraphics[width=0.98\columnwidth]{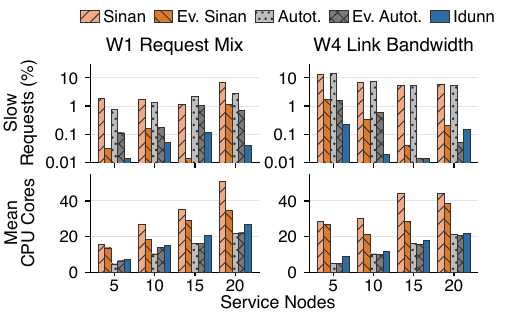}
  \vspace{0mm}
  \caption{Slow requests and mean CPU cores on SocNet with
  different numbers of nodes.}
  \label{fig:scale}
  \vspace{-1mm}
\end{figure}

\noindent \textbf{1. Cluster Size.} Figure~\ref{fig:scale} shows the
fraction of slow requests and the mean CPU cores on SocNet with
5, 10, 15, and 20 nodes, under W1 and W4.
\emph{Idunn} keeps slow requests at or below 0.23\% at every size. Its
cores grow with the cluster, but stay below \emph{evolved Sinan}. \emph{Evolved Autothrottle} uses fewer cores than
\emph{Idunn}, but has more slow requests at most sizes.

\begin{figure}[h]
\vspace{0mm}
  \centering
  \includegraphics[width=\columnwidth]{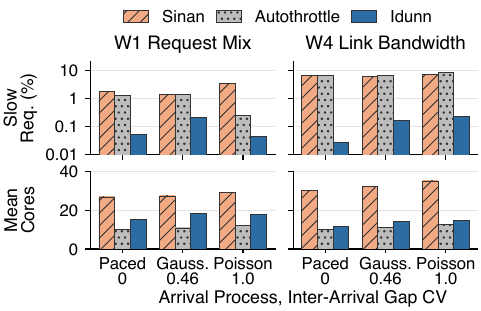}
  \vspace{-3mm}
  \caption{Slow requests and mean CPU cores on SocNet with
  different arrival processes.}
  \label{fig:arrival}
  \vspace{0mm}
\end{figure}

\vspace{1pt}
\noindent \textbf{2. Arrival Pattern.} We evaluate \emph{Idunn}
with burstier workloads. Figure~\ref{fig:arrival} shows the
fraction of slow requests and the mean CPU cores on SocNet under
W1 and W4, with three arrival processes of increasing burstiness:
evenly spaced, Gaussian, and Poisson. The coefficient of variation (CV)
of the time between two requests is 0, 0.46, and 1.0, respectively.
Burstier arrivals raise the slow requests of \emph{Idunn} to at most
0.23\%, with up to 3 more cores. In contrast, \emph{Sinan}
and \emph{Autothrottle} frequently have more than 1\% slow requests.

\begin{figure}[h]
\vspace{-2mm}
  \centering
  \includegraphics[width=0.95\columnwidth]{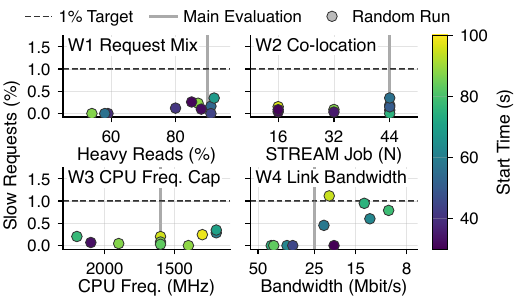}
  \vspace{0mm}
  \caption{Slow requests of \emph{Idunn} under runtime conditions with
  random strength and start time. Each point is one run.}
  \label{fig:random}
  \vspace{-3mm}
\end{figure}

\vspace{1pt}
\noindent \textbf{3. Strength and Start Time of the Conditions.} We
also evaluate \emph{Idunn} when each condition varies in strength and
in the time at which it starts. The strength of a condition is the share
of heavy requests (W1), the intensity of the co-located job (W2), the
CPU frequency of the node (W3), and the bandwidth of the link (W4). In
each run, we pick the strength and the start time at random.
Figure~\ref{fig:random} shows the fraction of slow requests of
\emph{Idunn} while the condition is active, for each run. Under
W1--W3,
\emph{Idunn} keeps slow requests below 0.4\% in every run, including
the ones with a stronger condition. Under W4, slow requests grow as
the link gets slower, but stay below 1\% in all runs except one, which
slightly exceeds it.

\begin{figure}[h]
\vspace{0mm}
  \centering
  \includegraphics[width=0.95\columnwidth]{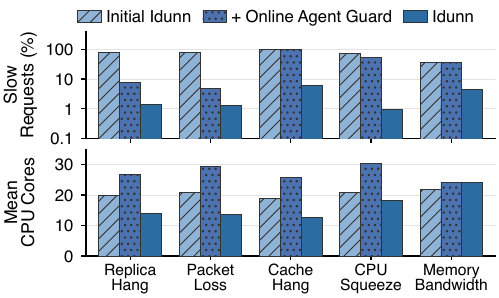}
  \vspace{0mm}
  \caption{Slow requests and CPU cores of \emph{Idunn} under five more
  runtime conditions, before evolution, with the online guard, and after
  evolution.}
  \label{fig:extra}
  \vspace{-4mm}
\end{figure}

\vspace{1pt}
\noindent \textbf{4. Other Runtime Conditions.}
We also evaluate
\emph{Idunn} under five more conditions, each of which breaks a
different assumption of its system model: a hung replica, a lossy link,
a hung cache, CPU contention that withholds the CPU that a quota grants,
and memory-bandwidth contention. Figure~\ref{fig:extra} shows the slow
requests and the CPU cores on SocNet with one trace, on a separate set
of nodes. Before evolution, \emph{Idunn}, which has evolved for W1--W4
but has never seen these conditions, has 36--100\% slow requests. The
online guard helps when routing or more resources address the cause,
as with the hung replica, but not when the cache hangs. Evolution adds
one observation per condition, and a new action when none fits, e.g.,
restarting the hung cache. It reduces slow requests by 8--77$\times$,
with at most as many cores as the guard.

\vspace{-2mm}
\section{Related Work}
\label{sec:related}
\vspace{-1mm}

\noindent \textbf{Resource controllers.}
Existing resource controllers allocate resources based on usage~\cite{k8s-hpa,k8s-vpa,autopilot,overcommit},
a latency model learned from data~\cite{sinan,firm,aware,twig,erlang,autothrottle}, or a latency model
encoded in analytical formulas~\cite{erms,derm,ursa,cilantro,snc-meister}. Runtime guards protect learned
controllers with a fallback or a certificate~\cite{simplex,neural-simplex,shielding,sol,ml-unsure,guardrails,canopy}.
Closest to Idunn, Galileo~\cite{galileo} certifies microservice autoscalers with a queueing model, under bounded
perturbations of arrival and service rates. Its guarantees hold only for perturbations within this model,
and an incident outside them requires its designers to extend the model by hand. Idunn instead detects such
model gaps at runtime and grows its system model automatically.

\noindent \textbf{Mitigating runtime conditions.}
Other work handles specific conditions, e.g., interference from co-located
jobs~\cite{bubbleup,bubbleflux,paragon,quasar,cpi2,heracles,parties,clite,twig,caladan}, load changes and
overload~\cite{nodens,topfull,rajomon}, and partial failures~\cite{grayfailure,failslow}, or diagnoses SLO
violations from traces~\cite{seer,sage} or with LLM agents~\cite{rcacopilot,rcagent,stratus,aiopslab,openrca}.
These systems target incidents that designers chose in advance, and the diagnosis systems locate the
faulty service. Idunn handles incidents that its designers did not anticipate, and its diagnosis
also identifies the part of the controller that is wrong.

\noindent \textbf{Evolutionary and LLM-driven systems design.}
LLM-guided evolution discovers algorithms and systems policies that an evaluator
scores~\cite{funsearch,alphaevolve,adrs,atumai,policysmith,vulcan,glia,simthesizer,lodestone}.
Recent systems also evolve policies at runtime~\cite{autopoiesis}, or guard LLM-generated policies and actions
with fixed guardrails~\cite{helios,arbiter}. In all of these systems, the evaluator or the guardrail stays fixed.
In Idunn, the evaluator is the controller's own system model, and offline evolution grows this model whenever
the real system reveals a missing feature.

\vspace{-2mm}
\section{Conclusion}
\label{sec:conclusion}
\vspace{-1mm}

Resource controllers rely on a simplified model of the system they
control. This paper showed that the real system often departs from this
model at runtime, and that modeling every feature in advance is
impractical. We presented \emph{Idunn}, a framework that grows a
controller's system model at runtime. Idunn makes the model
explicit, detects when the real system departs from it, protects the SLO
online, and evolves the controller offline to close the gap. Over
state-of-the-art controllers, Idunn reduces SLO violations by
27--37$\times$, while using 46\% fewer CPU cores than the more accurate
one.

\bibliographystyle{plain}
\bibliography{refs}

\end{document}